\documentclass[10pt,letterpaper]{article}
\usepackage[T1]{fontenc}
\usepackage[margin=0.8in,top=0.72in,bottom=0.75in]{geometry}
\usepackage{lmodern}
\usepackage{array,booktabs,tabularx}
\usepackage[table]{xcolor}
\usepackage{titlesec}
\usepackage{hyperref}
\definecolor{StudioGreen}{HTML}{38634C}
\definecolor{StudioPale}{HTML}{EEF3EB}
\titleformat{\section}{\normalfont\Large\bfseries\color{StudioGreen}}{\thesection}{1em}{}
\titleformat{\subsection}{\normalfont\large\bfseries\color{StudioGreen}}{\thesubsection}{1em}{}
\titlespacing*{\section}{0pt}{2.5ex plus .7ex minus .2ex}{1.2ex plus .2ex}
\titlespacing*{\subsection}{0pt}{2ex plus .6ex minus .2ex}{.8ex plus .2ex}
\hypersetup{colorlinks=true,linkcolor=StudioGreen,citecolor=StudioGreen,urlcolor=StudioGreen,
  pdftitle={Decision Models for Continuous Semantic Queries in VectraFlow-D},
  pdfauthor={Peter Popescu, Shu Chen, Ugur Cetintemel, Deepti Raghavan}}
\title{\textcolor{StudioGreen}{\textbf{Decision Models for Continuous\\Semantic Queries in VectraFlow-D}}}
\author{Peter Popescu, Shu Chen, Ugur Cetintemel, Deepti Raghavan}
\date{December 2026}

\begin{document}
\begingroup
\centering
{\LARGE\bfseries\color{StudioGreen} Decision Models for Continuous\\
Semantic Queries in VectraFlow-D\par}
\vspace{12pt}
{\large Peter Popescu, Shu Chen, Ugur Cetintemel, Deepti Raghavan\par}
\vspace{4pt}
{\normalsize Brown Database Group, Brown University\par}
\vspace{4pt}
{\small December 2026\par}
\vspace{4pt}
{\small
\makebox[0pt][r]{\href{https://database.cs.brown.edu/vectraflow-d/}{Project website and demonstrations}\enspace}%
\textperiodcentered%
\makebox[0pt][l]{\enspace\href{https://github.com/brown-db/vectraflow-d}{Source code and documentation}}\par}
\endgroup
\vspace{4pt}
\begin{abstract}
Continuous semantic queries repeatedly evaluate natural-language conditions over arriving records. Many of these evaluations require a decision rather than generated text: whether an article matches a question, whether a new record continues a semantic window, or how relevant a record is to a standing query. Building on the decision-model implementations described in Continuous Prompts, we present VectraFlow-D, a software release that includes a library and the VectraFlow Studio interface for composing, executing, and inspecting continuous semantic queries over archived and live data. The execution engine maintains query state, and each operator uses a backend suited to its task. This report focuses on implementation and functionality rather than query optimization or comparative performance.
\end{abstract}

\section{Introduction}

Consider monitoring a news feed for developments in international relations or maintaining a shortlist of new research papers relevant to a particular topic. Such applications require a query that remains active as new data arrives. Repeatedly prompting a language model over an expanding history is one way to implement this behavior, but it can repeat work and leave the management of retained records implicit.

Continuous Prompts introduces semantic windows, dynamic grouping, and continuous retrieval in VectraFlow, evaluates alternative implementations including decision models, and develops adaptive query optimization \cite{continuous-prompts}. VectraFlow's underlying dataflow engine and its broader semantic processing interface are described separately \cite{vectraflow-cidr,vectraflow-demo}. VectraFlow-D accompanies that research with a library, a declarative pipeline interface, and VectraFlow Studio. This report describes the supported operator variants and their use in concrete applications.

Decision models provide an alternative to generating a textual answer whenever a query requires a constrained judgment. JEVDB explores this approach for semantic SQL over batch data \cite{jevdb}. In the continuous setting, the model evaluates a local semantic condition, while the operator determines how the result changes its state and when to publish output. The prototype combines decision-based and generative operators in a common execution interface.

\section{Decision models as operator backends}

A Jev-compatible decision endpoint evaluates a natural-language question against supplied text and returns a typed answer, such as a binary decision or a choice among declared options \cite{jev}. The implemented decision operators primarily use the yes score returned by the endpoint (\texttt{noul}). They can compare this score to a threshold or use it to rank records without generating and parsing a textual completion for each judgment. Different decision models can serve the same interface if they implement its response contract. Our captured decision-model executions use KEV \cite{kev}.

A decision model does not itself maintain a window, ranking, or reference relation. These remain the responsibility of the streaming operators. For a standing question $q$ and incoming record $x$, let $s_q(x)$ denote the model's yes score. A filter admits $x$ when $s_q(x)$ meets a configured threshold, whereas a ranking operator uses the same kind of score to update its retained candidates. The score is a model judgment, not a calibrated confidence estimate.

Not all semantic operations can be reduced to this interface. Generating an extracted field, summarizing a collection of records, or inventing a new group label requires a generative model. The library therefore supports decision, generative, and embedding backends rather than requiring every operator to use a decision model.

\section{Semantic operator implementations}

Table~\ref{tab:operators} summarizes the variants exposed through the pipeline interface using the terminology of Continuous Prompts \cite{continuous-prompts}. For filtering and ranking, \texttt{sem\_} denotes fixed user-written questions, while \texttt{cts\_} denotes questions instantiated from a reference relation. Both families operate on arriving data. The distinction is independent of window scope or publication policy.

\begin{table}[htbp]
\centering\small
\setlength{\tabcolsep}{5pt}
\renewcommand{\arraystretch}{1.16}
\begin{tabularx}{\linewidth}{@{}>{\raggedright\arraybackslash}p{0.27\linewidth}>{\raggedright\arraybackslash}p{0.17\linewidth}>{\raggedright\arraybackslash}X@{}}
\toprule
\rowcolor{StudioPale}
\textbf{Operator} & \textbf{Backend} & \textbf{Implemented behavior} \\
\midrule
\texttt{sem\_filter} & Decision & Forward tuples that satisfy a standing question. \\
\texttt{sem\_topk} & Decision & Rank tuples for a fixed question over a landmark or closed window. \\
\texttt{sem\_window} & Decision & Segment tuples using pairwise continuity and a size limit. \\
\texttt{cts\_filter} & Generation + decision & Bind a generated question template to each reference row and route tuples to all matching questions. \\
\texttt{cts\_topk} & Generation + decision & Rank routed matches separately for each reference-bound question within each window. \\
\texttt{sem\_map} & Generation & Generate typed fields for each tuple. \\
\texttt{sem\_agg} & Generation & Summarize a closed window (non-incremental). \\
\texttt{sem\_groupby} (dynamic) & Generation & Assign tuples to live groups or create new ones. \\
\texttt{sem\_join} & Embeddings & Match two finite inputs by embedding similarity. \\
\bottomrule
\end{tabularx}
\caption{Operator variants exposed through the pipeline interface, named according to Continuous Prompts. Decision backends use a Jev-compatible interface. Join, aggregation, and reference retrieval have the execution limits described below.}
\label{tab:operators}
\end{table}

\subsection{Filtering and ranking}

A semantic filter (\texttt{sem\_filter}) asks a fixed question of each record and forwards the original record if its score reaches the threshold. Semantic top-$k$ (\texttt{sem\_topk}) ranks records against a fixed question. In the landmark-window variant, the window begins at run creation and has no automatic expiration. A size-$k$ min-heap maintains the best candidates for each configured question. The operator publishes changes to the visible ranking as records arrive, subject to a configurable minimum score.

The closed-window variant instead ranks members against a fixed question when a window completes. Selection resets for each window. These variants differ in their window scope and publication policy, not in how their questions are defined.

\subsection{Semantic windowing}

The implemented tumbling \texttt{sem\_window} variant compares the arriving record with the immediately preceding record under a natural-language continuity instruction. If the model's continuity score falls below the threshold, the previous window closes and the arriving record begins a new one. A size limit can also close a window without a model decision. This limit is required for external feeds. The final window is emitted at end of input for finite streams.

A closed window can feed a ranking or aggregation operation. The boundary decision is local to adjacent records, so a sequence of individually similar records may gradually drift away from its original subject.

\subsection{Reference-bound continuous retrieval}

Continuous filtering (\texttt{cts\_filter}) associates arriving records with questions derived from a reference relation, such as a table of companies in a portfolio. A generative model creates one question template from the query intent and reference schema. Binding the template to each reference row instantiates a question. This resembles publish-subscribe processing: each reference row defines a subscription, and a decision model evaluates incoming records against the subscriptions, routing each record to every match. Reference insertions and removals change the subscriptions without regenerating the template.

Continuous top-$k$ (\texttt{cts\_topk}) ranks routed candidates separately for each bound question. The implemented variant publishes per-reference rankings when a window closes. Reference changes are currently supported through scheduled insertions and removals during finite replay. Live reference updates remain future work.

\subsection{Operators using other model capabilities}

Semantic map generates schema-checked fields from each input record while preserving the original row. Window aggregation buffers a bounded window and generates a typed summary at completion, but does not implement the incremental summary updates described in Continuous Prompts.

Dynamic group-by maintains a catalog of groups and uses generation to assign each record or create a new group label. The Python operator API also supports static grouping using Jev to select among predefined groups. The core library contains an experimental hybrid that uses Jev to select among existing groups or request a new group, with generation for new labels \cite{continuous-prompts}. The pipeline interface and Studio currently expose the generative dynamic variant, with a configured catalog limit.

Semantic join currently uses embeddings of selected text fields and a cosine-similarity threshold to match two finite inputs. It emits pairs after both inputs complete, optionally limiting the number of matches per left record. A decision model could evaluate a candidate pair instead, but that is not the join backend exposed by this prototype. A bounded, incremental stream-to-stream join is also not yet implemented here.

\section{Building continuous queries}

VectraFlow-D exposes these operators through a Python execution interface and VectraFlow Studio. A declarative pipeline specification describes the source, operator sequence, natural-language conditions, and model profiles. Validation checks that the selected operators can exchange the specified records and that the appropriate model capabilities are configured. The same validated plan determines both the displayed pipeline and the runtime execution graph.

Sources include archived-data replay, RSS/Atom feeds, and Bluesky Jetstream. Compatible record-processing operators such as map, filter, and group-by can be chained and followed by ranking or a supported window operation. Reference retrieval and finite join have additional input requirements and use dedicated plan shapes. The prototype supports constrained compositions rather than arbitrary operator graphs.

Studio allows users to configure and execute a pipeline, inspect intermediate results and model scores, and observe state changes as records arrive. Pipeline configurations can be imported and exported. Programmatic users work with the same specification. Endpoints and credentials are configured separately. Archived recordings retain their original configuration identifiers, which may differ from the operator terminology used here. Installation instructions, example configurations, and the API are provided in the accompanying artifact \cite{artifact}.

\section{Example applications}

\paragraph{Continuous news monitoring.} A watchlist over the chronological W2E news dataset \cite{w2e} asks whether each article reports a concrete development in Cuba--US relations, such as a change in diplomatic or travel policy. The landmark-window \texttt{sem\_topk} retains up to three articles. In a captured KEV execution, an article reporting the start of the U.S. president's Havana visit entered at rank two, displacing a security-conference article before the input ended. This illustrates incremental ranking changes over a finite replay, not the accuracy of the ranking against independent annotations. The artifact includes this recorded execution for demonstration without an inference service.

\paragraph{Case study: continuous research monitoring.} We deployed a research monitor over the arXiv \texttt{cs.AI} RSS feed from November 18 to 21, 2026. The source polled hourly for feed updates \cite{arxiv-rss}. A \texttt{sem\_filter} screened titles and abstracts for work on semantic stream processing or efficient language-model inference. Each accepted announcement was then evaluated against two fixed questions, one per topic, with a separate landmark-window \texttt{sem\_topk} ranking for each. Both operators used a quantized KEV-4B model (\href{https://huggingface.co/ggml-org/Kev-4B-GGUF}{\texttt{Q4\_K\_M}}) served locally through a Jev-compatible endpoint, with filter and ranking eligibility thresholds of 0.5.
\begin{center}
\small
\fcolorbox{StudioGreen}{StudioPale}{\strut arXiv RSS}\quad$\longrightarrow$\quad
\fcolorbox{StudioGreen}{StudioPale}{\strut \texttt{sem\_filter}}\quad$\longrightarrow$\quad
\fcolorbox{StudioGreen}{StudioPale}{\strut \texttt{sem\_topk} (two lists)}
\end{center}
Over approximately 79 hours, the monitor processed 782 announcement records: 20 imported at startup and 762 from two subsequent feed editions. Of these, 82 passed the filter, resulting in 946 model decisions across filtering and ranking and 39 published ranking updates. No inference errors were recorded. The largest arrival batch (400 records) was processed in approximately five minutes, and polling continued after processing completed.

A selective review of the resulting shortlists found relevant inference work on model escalation, attention serving, and KV-cache eviction. The semantic-stream shortlist was less specific, including adjacent work on agent context management and continuous signal processing. These examples illustrate both the utility of continuously updated research shortlists and their dependence on the model and query. The deployment demonstrates live ingestion and incremental ranking over an external feed. It does not establish retrieval accuracy or sustained throughput. The retained trace covered the latest 2,000 of 3,579 events, and long-term memory stability was not measured.

\section{Limitations and future work}

Decision quality depends on the model, question, and input distribution. Thresholds may not transfer between queries, and ranking or boundary errors can affect subsequent outputs. A persistent shortlist can retain irrelevant high-scoring records indefinitely. Continuous Prompts evaluates alternative implementations and adaptive optimization, including model selection, batching, and operator fusion \cite{continuous-prompts}. We do not reproduce those comparisons here. Integrating adaptive planning into this prototype and evaluating its live workloads remain future directions.

VectraFlow-D currently runs locally with in-memory execution state, bounded trace retention, and no durable recovery of source progress. Integration with existing streaming infrastructure, such as Apache Kafka, would enable VectraFlow-D to serve as a semantic processing stage within larger data pipelines. Supporting fault-tolerant execution would require coordinated checkpointing of source positions and operator state, along with explicit recovery and output delivery guarantees.

Incremental aggregation, bounded streaming joins, live reference updates, and broader operator compositions are opportunities for extending the library. Natural-language pipeline authoring can also build on the existing validated specification. VectraFlow-D provides a foundation for these extensions.

\end{document}